\documentclass[aps,prl,twocolumn,superscriptaddress,longbibliography]{revtex4-2}
\usepackage{amsmath, physics,amssymb}
\usepackage[T1]{fontenc}
\usepackage{amsmath,amssymb,mathtools}
\usepackage{amsthm}
\usepackage{graphicx}
\usepackage{booktabs}
\usepackage{xcolor}
\usepackage{microtype}

\usepackage[colorlinks=true,linkcolor=blue,citecolor=blue,urlcolor=blue]{hyperref}
\usepackage[capitalise,nameinlink,noabbrev]{cleveref}

\graphicspath{{figures/}}
\setcitestyle{sort&compress,numbers}

\newtheorem{theorem}{Theorem}

\theoremstyle{definition}
\newtheorem{definition}{Definition}
\theoremstyle{remark}

\begin{document}

\title{Local irreducible polarizability cannot explain cuprate subquadratic loss peak dispersion}

\author{Jian Xian Sim}
\email{simjianxian@u.nus.edu}
\affiliation{Centre for Quantum Technologies, National University of Singapore, 3 Science Drive 2, Singapore 117543}

\date{\today}

\begin{abstract}
Transmission electron energy-loss spectroscopy (T-EELS) on $Ca_{1.9}Na_{0.1}CuO_2Cl_2$ for momenta $q < 0.3\text{\AA}^{-1}$ measured a loss function peak around $\sim 1eV$ dispersing with energy $\omega_* \sim q^\alpha, \ \alpha<2$. We consider existing models of this peak including Lindhard theory, strong local correlations, criticality, holography, and we define a property of \textit{local} irreducible polarizability such models share. We prove that \textit{local} systems with layered Coulomb interaction produce in-phase loss peak dispersion $\omega_* \sim q^2$. Therefore, we propose that a \textit{nonlocal} irreducible polarizability explains the T-EELS result.
\end{abstract}
\maketitle

\paragraph*{Introduction}
\begin{figure*}
    \centering
    \includegraphics[width=1.0\linewidth]{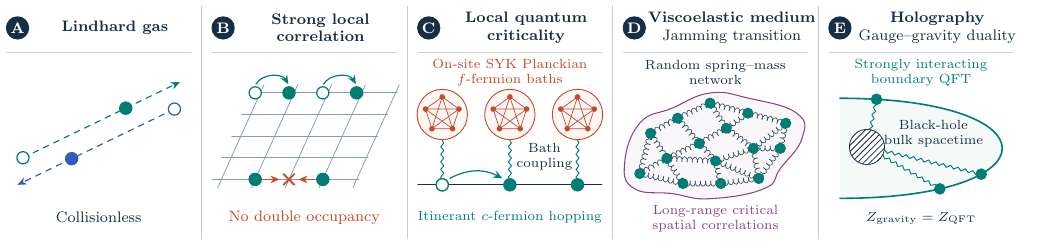}
    \caption{Non-exhaustive sample of existing physical models for the $\sim 1eV$ loss peak in cuprates~\cite{Nucker1989,Greco_2016,Wang_2023,Thornton2023,vandenEede2023Plasmons}, where they satisfy Definition 1 of being local, and Theorem 1 is applicable, implying that the loss peak in these theoretical models disperse as $\omega_* \sim q^2$. These models thus contradict the T-EELS measurement that $\omega_* \sim q$ in an underdoped cuprate~\cite{Schuster2010}. Solid circles refer to the charge location at snapshot, empty circles are where they came from before hopping over.}
    \label{fig:localexamples}
\end{figure*}
The irreducible polarizability (also called proper polarizability) is a fundamental property in many-body physics, quantifying charge dynamics and screening~\cite{Giuliani2005}. It captures how the charge density reorganizes in linear response to the total electric potential inside the system (not the external potential)~\footnote{It should be emphasized that the irreducible polarizability is a basic property of linear response and defined independently of diagrammatic perturbation theory~\cite{Giuliani2005}. However, it has been discussed in a conceptually muddled manner unfortunately, in at least one textbook with strong emphasis on diagrammatic formalism, which will not be named. Notably, AI tools also have repeatedly made related conceptual errors such as calling $W^R = V/(1+ V \Pi_{irr})$ an `RPA-expression', possibly influenced by such textbooks used as training data.}. An experimentally measurable quantity called the dielectric loss function directly relates to the irreducible polarizability. 

Since the discovery of high temperature superconducting cuprates~\cite{Bednorz1986}, the nature of its charge dynamics has been hotly debated. One aspect of this debate focuses on anomalous scaling laws in resistivity and optical conductivity~\cite{Varma_1989, Phillips_2022}. 

However, resistivity derives from the zero-frequency limit of the optical conductivity, and optical conductivity itself derives from the zero-momentum limit of the loss function. Therefore, in principle there is a hierarchy of physical information contained in these quantities: the loss function reveals the most about intrinsic charge dynamics. 

Experimentally measuring the loss function of a material places strong constraints on its candidate theories. Thus, this work investigates how qualitative features of the loss function, specifically its peak, sharply constrains the structure of the irreducible polarizability.

Scientific instruments have been developed to measure the loss function's dependence on energy and momentum, a classic example being transmission electron-energy loss spectroscopy (T-EELS)~\cite{Nucker1989, Fink1989}. The operating principle of T-EELS is to direct a high-energy electron beam to pass through the material and scatter, then measure the intensity spectrum of outgoing electrons across different momentum and energies~\cite{abbamonte2024collectivechargeexcitationsstudied}. One extracts the loss function from this outgoing intensity spectrum~\cite{abbamonte2024collectivechargeexcitationsstudied}. In more recent years, reflection EELS at a high resolution has been developed~\cite{Zhu2015HREELS}.

 A key feature of the loss function is its peak dispersion energy $\omega_*$ and its dependence on momentum in the limit $q \rightarrow 0$, often scaling as $\omega_* \sim q^\alpha$ for some dispersion exponent $\alpha$. In general, the  dispersion is non-analytic as a function of momentum $q$. For example, a simple two-dimensional electron gas has plasmon dispersion $\omega_* \sim q^{0.5}$~\cite{PhysRevLett.18.546}. 

However, here we prove a counterintuitive theorem (Theorem~\ref{thm:locality}) for layered materials: the loss peak dispersion scales as $\omega_* \sim q^2$ at small $q$ (up to a gap $\omega_0$) for any \textit{local} irreducible polarizability, defining \textit{local} through analytic structure in Definition~\ref{defn:locality}. Theorem~\ref{thm:locality} does not apply to the two-dimensional electron gas previously discussed, as it is not layered.

Theorem~\ref{thm:locality} is model-independent and thus widely applicable, it does not impose preconceptions about the physical origin (e.g. plasmon) of a given loss function peak. We apply Theorem~\ref{thm:locality} to some existing \textit{local} models of cuprates whose goal is to model the $\sim 1eV$ broad peak (see Fig~\ref{fig:localexamples})~\cite{Nucker1989, Greco_2016,Wang_2023,Thornton2023,vandenEede2023Plasmons}. We start from Lindhard screening, move toward models based on strong local correlations and criticality, and end with the Gubser-Rocha holographic model. 

We then consider the \textit{nonlocal} model introduced in~\cite{sim2026nonlocalityrelatescupratephotoemission} and contrast it to previous examples.

\begin{figure}
    \centering
    \includegraphics[width=1.0\linewidth]{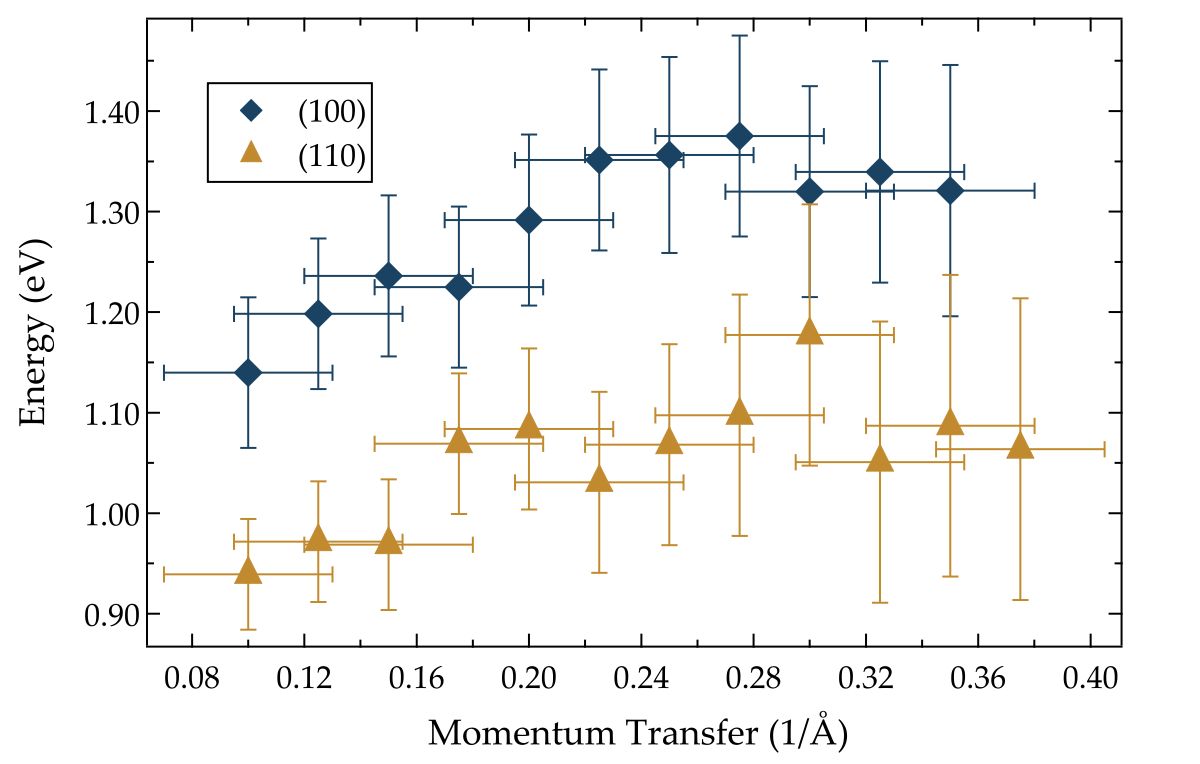}
    \caption{Momentum-dependent dispersion of the $\sim 1eV$ peak's energy measured by T-EELS on $Ca_{1.9}Na_{0.1}CuO_2Cl_2$, almost linear for momenta $q < 0.3\text{\AA}^{-1}$~\cite{Schuster2010}. Figure 3.17 of~\cite{Schuster2010}, reproduced with permission from Roman Schuster.}.
    \label{fig:schuster}
\end{figure}

Perhaps the most striking application of Theorem~\ref{thm:locality} concerns a T-EELS experiment on the underdoped cuprate $Ca_{1.9}Na_{0.1}CuO_2Cl_2$ by Roman Schuster, focusing on the $\sim 1eV$ peak for small momentum transfers $q < 0.3 \text{\AA}^{-1}$~\cite{Schuster2010} (see Fig ~\ref{fig:schuster}). This loss function peak exists in various cuprates across wide range of dopings from underdoped to overdoped samples, its physical origin remains controversial after almost forty years~\cite{abbamonte2024collectivechargeexcitationsstudied}. 

Schuster's experiment  measured a subquadratic dispersion as $\omega_* \sim q^\alpha$ for $\alpha < 2$. In Schuster's words, `the plasmon scales almost linearly with momentum and definitely not quadratically,
at least for small momentum transfers'~\cite{Schuster2010}. The same observation was stated more mildly in Schuster et al.~\cite{SchusterPhysRevB.86.245112}~\footnote{The exact words are `In contrast to our observation from
Fig. 2 [data from~\cite{SchusterPhysRevB.86.245112}, with less data points than in the original thesis~\cite{Schuster2010}], however, all these experiments [Other experiments on optimally-doped cuprates by Fink~\cite{Nucker1989} etc.] show a quadratic
plasmon dispersion that follows the conventional behavior
predicted for simple metals'}.

Taking Schuster's statement seriously casts significant doubt on theories with local irreducible polarizabilities that aim to explain the $\sim1eV$ broad peak. One thus needs to consider the broader physical significance of nonlocality in interpreting the T-EELS result. 

Mathematical technicalities that obscure the main physical ideas will be relegated to the footnotes.
\paragraph*{Setup and no-go theorem}
We first define relevant notions. We consider a dynamically screened interaction between charge carriers $W^R(q,\omega) = \frac{V_F(q)}{\epsilon(q,\omega)}$ for in-plane momentum $q$ and frequency $\omega$. Here, $\epsilon(q,\omega)$ is the dielectric function, $V_F(q)$ is the in-phase sector of the layered Coulomb interaction found by Fetter to be~\cite{Fetter1974LayeredElectronGas}
\begin{equation}
    V_F(q) = \frac{2\pi e^2}{\epsilon_b q} \coth(\frac{qd}{2}).
\end{equation}
where $d$ is the inter-plane distance of a periodically layered material, $\epsilon_b$ is the background dielectric constant. $V_F(q)$ quantifies the Coulomb interaction energy
associated with in-plane charge density fluctuations
that are identical across all layers ($q_z=0$).

From linear response theory~\cite{Giuliani2005}, dynamical screening is related to the layered Coulomb interaction through the irreducible polarizability $\Pi^R_{irr}$ as
\begin{equation}
[W^R(q,\omega)]^{-1} = V^{-1}_F(q) + \Pi^R_{irr}(q,\omega),
\end{equation}
allowing us to rewrite the dielectric function as $\epsilon = 1+V_F \Pi^R_{irr}$.

The quantity extracted from momentum-resolved electron energy-loss spectroscopy is the dielectric loss function 
\begin{equation}
    L(q,\omega) \equiv -Im \epsilon^{-1}(q,\omega)
\end{equation}

\begin{definition}[Local irreducible polarizability]
\label{defn:locality}
    We define an irreducible polarizability as \textit{local} if and only if a partial series for $\Pi^R_{irr}(q,\omega)$ can be written as 
\begin{equation}
    \Pi^R_{irr}(q,\omega) = q^2 [\Pi^{(2)}(0,\omega) + q^2 \Pi^{(4)}(0,\omega) + o(q^2)].
\end{equation}
The above condition is defined in the $C^2_\omega(I)$ norm~\footnote{Precisely, this means that the
locality expansion holds in $C^2_\omega(I)$ for some frequency
neighbourhood $I$ of $\omega_0$, i.e.,
$\|\Pi_{\rm irr}(q,\cdot)/q^2
-\Pi^{(2)}(0,\cdot)
-q^2\Pi^{(4)}(0,\cdot)\|_{C^2(I)}=o(q^2)$,
where $\|f\|_{C^2_\omega(I)}
=\max_{n=0,1,2}\sup_{\omega\in I}
|\partial_\omega^n f(\omega)|$. Physically speaking, the informal writing of spatial locality in Eqn (4) can be flexibly defined to be measured in other norms. For our purposes we choose the $C^2_{\omega}(I)$ norm that ensures frequency regularity.}.
\end{definition}
 Here $\Pi^{(n)}(q,\omega)$ is the $n$-th series coefficient and a remainder term $o(x)$ (not necessarily a series expansion itself), means it satisfies $\lim_{x\rightarrow 0} \frac{o(x)}{x} = 0$, from now on we use these two notations for general variables. Note that we require the zero-th order term $\Pi^{(0)}(q,\omega) = 0$ to satisfy charge conservation. In real space (Fourier transform momentum $q^2 \leftrightarrow -(\nabla_r)^2$), the condition of \textit{locality} corresponds to the existence of a spatially-local gradient expansion for the irreducible polarizability, up to the quartic term $ [(\nabla_{r})^2]^2$.  

One example of a \textit{nonlocal} irreducible polarizability is 
\begin{equation}
    \Pi^R_{irr}(q,\omega) = q^2[ \Pi^{(2)}(0,\omega) + |q|^{\alpha} \Pi^{(\alpha+2)}(0,\omega) + o(|q|^\alpha)],
\end{equation} for $1\le \alpha <2$ since $\lim_{x\rightarrow 0} \frac{|q|^{\alpha}}{q^2}$ diverges, arising from superdiffusive hydrodynamics~\cite{sim2026nonlocalityrelatescupratephotoemission} discussed later.

We now formulate the no-go theorem.
\begin{theorem}[Locality constraint on peak dispersion]
\label{thm:locality}
Suppose that $\Pi^R_{irr}$ is local, and for $\omega_0 > 0$ either

(1) $L(0,\omega)$ has a
nondegenerate maximum at $\omega_0$, with
$\epsilon(0,\omega_0)\neq 0$ or 

(2) An undamped plasmon at $\omega_0$ arises from a simple zero $\epsilon(0,\omega_0) = 0$ with $\partial_\omega\epsilon(0,\omega_0)\neq 0$.

Then, for sufficiently small $q$, there exists a
unique loss peak position $\omega_*(q)$ in a neighbourhood
of $\omega_0$, satisfying
\begin{equation}
    \omega_*(q)
    = \omega_0 + \omega^{(2)}(0)q^2 + o(q^2)
\end{equation}
as $q\to 0$.
\end{theorem}
Case (1) of the theorem is the experimentally relevant one. Case (2) is just a technically laborious case to encompass idealized theoretical models such as a collisionless electron gas~\cite{Lindhard1954}.

Quadratic dispersions have been measured in stage I and stage II graphite intercalation compounds~\cite{Mele1981LowFP}, theoretically explained using a local polarizability based on band structure. In contrast, for $\omega_* \sim q$ in the underdoped cuprate measured by Schuster, we consider the contrapositive of our result. If the other caveats in our theorem hold (which we deem experimentally reasonable), the key quantity $\Pi^R_{irr}$ describing cuprate many-body charge response is \textit{nonlocal}. 

The converse of Theorem~\ref{thm:locality} is false because a nonlocal $\Pi^R_{irr}$ can still have $\omega_* \sim q^2$ dispersion. Extracting the peak dispersion does not give the full information of the loss function, making the implication one-way.

\paragraph*{Proof sketch}
The main idea is to consider partial series and apply tools from real analysis~\cite{rudin1976principles}.

The layered Coulomb interaction is 
\begin{equation}
    V_F(q) = \frac{v^{(-2)}}{q^2} + v^{(0)} + o(1),
\end{equation}
when combined with a local $\Pi^R_{irr}$ in $\epsilon = 1+V_F \Pi^R_{irr}$, gives
\begin{equation}
    \epsilon(q,\omega) = \epsilon(0,\omega)
+ \epsilon^{(2)}(0,\omega)q^2
+ o(q^2).
\end{equation}
We assume here $\epsilon(q,\omega) \ne 0$ (see Appendix otherwise), the loss function $L(q,\omega) \equiv -Im \epsilon^{-1}(q,\omega)$ expands similarly to Eqn (8).

Finally, for the peak $\partial_\omega L(q,\omega_*(q)) = 0$, expanding in $[\omega_*(q)-\omega_0]$ about the nondegenerate maximum $\omega_0$, we make $\omega_*(q)$ the subject to obtain the desired
\begin{equation}
    \omega_*(q) = \omega_0 - \frac{\partial_\omega L^{(2)}(0,\omega_0)}{\partial_\omega^2L^{(0)}(0,\omega_0)} q^2 + o(q^2).
\end{equation}

\paragraph*{Local examples: From Lindhard to holography}
We discuss the physical setup underlying several models of the $\sim 1eV$ broad peak in cuprates. These models incorporate substantially different mechanisms of electronic correlation, dissipation and criticality (see Fig~\ref{fig:localexamples}). However, these models remarkably share the local spatial structure $\Pi^R_{irr} \sim q^2 (1 + q^2 + o(q^2))$~\footnote{We retain the overall sign conventions of the original
references, even if they differ from ours.}, as used in our Definition~\ref{defn:locality} and they further satisfy the conditions of our Theorem~\ref{thm:locality}. 

This list is certainly not exhaustive, and is meant to provide a taste of each school of thought. One can check if Theorem~\ref{thm:locality}'s hypotheses are satisfied, for other models not discussed here.

(A) \textit{The two-dimensional electron gas finite temperature Lindhard function} models a collisionless electron gas~\cite{Lindhard1954}. It has been used for many years to model cuprates such as Bi2212 and Bi2223~\cite{Nucker1989, schuster2026contrastingonetwoparticleexcitations}.

The physical picture is that of electrons moving
collisionlessly, whose momentum distribution is
reorganized by a prescribed oscillating electric potential with frequency $\omega$ and momentum $q$~\footnote{Note that the self-consistent time-dependent mean-field analysis in the full Lindhard theory~\cite{Lindhard1954} is downstream of defining this irreducible polarizability.}.
The electric potential oscillation induces
particle-hole excitations by transferring electrons
from momentum $k$ to $k+q$. The irreducible
polarizability is obtained by summing over these transitions as
\begin{equation}\label{eqn:lindhard}
    \Pi^R_{Lindhard}(q,\omega) \propto \int \frac{d^2k}{(2\pi)^2} \frac{f_T(E_k) - f_T(E_{k+q})}{\omega + i 0^+ + E_k - E_{k+q}} 
\end{equation}
where $f_T(\epsilon) = 1/(e^{(\epsilon-\mu)/T}+1)$ is the Fermi-Dirac distribution. The equation can be interpreted as:

(i) Numerator: the difference in occupation probabilities between the initial and final momentum states, while accounting for Pauli exclusion.

(ii) Denominator: the energy mismatch between the oscillating electric potential $\omega$ and the particle-hole excitation $E_{k+q}- E_k  $.

Although collisions between
electrons are absent, collective charge motion can
still decay into particle-hole excitations, a mechanism
known as Landau damping~\cite{PhysRevB.109.045431}.

Our definition of locality (and the subsequent Theorem~\ref{thm:locality}) is deliberately made economical to consider only the first two terms $q^2,q^4$, rather than full spatial analyticity. This distinction does matter, as the finite temperature Lindhard function contains exponentially small nonanalytic contributions $\sim e^{-\frac{m\omega^2}{2Tq^2}}$ from thermally activated particle-hole excitations. Thus $\Pi_{Lindhard}$ is local in Definition~\ref{defn:locality}, and  Theorem~\ref{thm:locality} is applicable~\footnote{The uniformity of the expansion in the
$C^2_\omega(I)$ norm follows from the angular-integrated
representation of the two-dimensional finite-temperature
Lindhard function [Eqs.~(4.44)-(4.45) of~\cite{Giuliani2005}]. Splitting the momentum integral
at a scale proportional to $\omega/q$, the low-momentum
contribution has a uniform binomial expansion, while
the high-momentum contribution and its frequency
derivatives are exponentially suppressed by the
Fermi-Dirac distribution.}. Expanding for a parabolic band dispersion $E_k = \frac{k^2}{2m}$ in the limit $v_F q \ll \omega$~\cite{Giuliani2005} Eqn~\ref{eqn:lindhard}, and evaluating the 
integral in two-dimensions, gives a more visually apparent form (c.f. Definition~\ref{defn:locality})
\begin{equation}
\begin{aligned}
\Pi^R_{2D}(q,\omega)
={}&\frac{n}{m\omega^2}q^2
+\frac{3n\langle v_x^2\rangle_T}{m\omega^4}q^4 + O(q^6),
\end{aligned}
\end{equation}
where $\langle v_x^2\rangle_T$ refers to thermal averaging of squared $x$-velocity, $n, m$ being electron density and mass. It is also elaborated in~\cite{Nucker1989, schuster2026contrastingonetwoparticleexcitations} that a quadratic plasmon dispersion $\omega_* \sim \omega_0 + \omega^{(2)} q^2 + ...$ arises in the Lindhard formalism for layered materials.

One can think of Lindhard theory as the simplest analytically tractable, systematic attack on the many-body electron problem, of notable historical importance.

(B) \textit{Large-N t-J-V model with no-double-occupancy} models strong local correlations~\cite{Greco_2016}. Specifically, two electrons cannot occupy the same site, defined through a modified electron operator $\tilde{c}_{i\sigma} \equiv c_{i\sigma}(1-n_{i\bar{\sigma}})$ where $\bar{\sigma}$ is the opposite spin of $\sigma$.  

For analytical control, the two spin degrees of freedom ($\sigma = \uparrow, \downarrow$) was modified to a tunable-N spin degrees of freedom, where they take the large-N limit in calculations~\cite{Greco_2016}. Greco et al. chose the Hamiltonian
\begin{equation}
\begin{aligned}
H ={}& -\sum_{ij\sigma} t_{ij}
\tilde{c}^{\dagger}_{i\sigma}\tilde{c}_{j\sigma}\\
&+ \sum_{\langle i,j\rangle} J_{ij}
\left(\mathbf{S}_i\cdot\mathbf{S}_j-\frac{1}{4}n_i n_j\right)\\
&+ \frac{1}{2}\sum_{ij} V_{ij}n_i n_j.
\end{aligned}
\end{equation}
Here, $t_{ij}$ is nearest-neighbour hopping term, $J_{ij}$ is the nearest-neighbour spin-spin interaction strength, $V_{ij} \sim 1/r_{ij}$ is the long-range Coulomb interaction. Note the spin-superexchange $\sim\mathbf{S}_i.\mathbf{S}_j$ effective Hamiltonian itself arises in the `strong local repulsion' $U \gg t$ limit of the doped Hubbard model, via a canonical transformation~\cite{Chao_1977, MacDonald_1988, PhysRevB.82.235117}.

This model captures strong local correlations by formulating the irreducible polarizability as only dependent on the local terms $t_{ij}, J_{ij}$~\cite{Greco_2016}, but not the nonlocal term $V_{ij}$. Thus this example satisfies Definition~\ref{defn:locality}~\footnote{In the large-$N$ formulation of~\cite{Greco_2016}, the irreducible polarizability
is proportional to the $(1,1)$ component of the inverse
of the six-component matrix obtained by removing the
explicit Coulomb term from Eqn (4).
The matrix elements are analytic near $q=0$ at
nonzero frequency, since the electronic dispersion
and vertices are trigonometric functions on a compact
Brillouin zone and the particle-hole denominators
remain uniformly nonvanishing.
The matrix is nonsingular at $q=0$ for nonzero doping
and bond mean field, while the $(1,1)$ component of
its inverse vanishes.
Together with inversion symmetry, this establishes
locality in the $C^2_\omega(I)$ norm.}, and Theorem~\ref{thm:locality} applies. It is also explained in~\cite{Greco_2016} that from a microscopic calculation of the full density response, they found quadratic peak dispersion $\omega_* \sim \omega_0 + \omega^{(2)} q^2 + ...$, corroborating our claim.

This example demonstrates even if one separately accounts for long-range interactions through $V_{ij}\sim 1/r_{ij}$, it is distinct from a genuinely nonlocal irreducible polarizability and cannot produce a subquadratic dispersion $\omega_* \sim q^\alpha, \ \alpha < 2$.

(C) \textit{Local quantum criticality: an SYK-like Marginal Fermi liquid~\cite{Wang_2023}}

A main goal of this model was to model the cuprate's rapid damping of the $\sim 1eV$ peak found in~\cite{husain2019crossover} when momentum is increased.

The model consists of two species of electrons:
itinerant $c$-electrons that hop between lattice sites,
and spatially immobile `SYK islands' of $f$-electrons residing on each
site. Each SYK island consists of $N$ localized electronic
orbitals, whose electrons interact randomly in an
all-to-all fashion, thus locally quantum-critical. Electron densities are fixed by chemical potentials $\mu_c,\mu_f$ for the respective electron types.

As the $c$-electrons propagate through the lattice,
they scatter off these SYK islands, acquiring
a marginal Fermi liquid self-energy~\cite{Varma_1989}. Thus, the
anomalous temporal dynamics originate from local
quantum-critical fluctuations, while spatial charge
transport is facilitated by conventional $c$-electron
hopping.

In an analytical approximation to the large-N theory they obtain~\cite{Wang_2023}
\begin{equation}
    \Pi^R_{SYK-MFL} = \frac{\nu_0 v_F^2 q^2}{F(\omega) - v_F^2q^2}
\end{equation}
where $F(\omega)$ is a singular complex function whose details do not matter for our discussion, only that $ F(\omega) \ne 0, \ F(\omega) \in C^2_\omega (I)$.
Expanding in small $q^2$ at fixed $\omega$, we have
\begin{equation}
    \Pi^R_{\mathrm{SYK-MFL}}(q,\omega)
    = \frac{\nu_0 v_F^2}{F(\omega)}q^2
    + \frac{\nu_0 v_F^4}{[F(\omega)]^2}q^4
    + O(q^6).
\end{equation}
The geometric series converges for $v_F^2 q^2 < |F(\omega)|$, which holds for sufficiently small $q$.

This example illustrates that highly unconventional
temporal dynamics of electrons, even those destroying
Landau quasiparticles, need not produce a nonlocal
irreducible polarizability.

(D) \textit{Viscoelastic medium with jamming transition} is a phenomenological model where the charged system is near a critical transition~\cite{Thornton2023}. It is motivated by analogy to rigidity transitions in granular media, modelled by masses and springs. They had a similar goal of modelling the cuprate's rapid $\sim 1eV$ peak damping with larger momentum. A rough mapping of their theoretical objects are

(i) Masses: coarse-grained parcels of the electronic entities.

(ii) Springs: emergent mechanical restoring forces opposing relative displacements of neighbouring parcels.

(iii) Longitudinal phonons: propagating compression waves of the electronic fluid.

(iv) Rigidity transition: the disappearance of sufficient mechanical constraints to sustain conventional elastic rigidity. The critical transition of their model is approached from the `rigid' phase, where removing `springs' causes the system to transition into the `floppy' phase. 

Probing at small momenta lower than the inverse critical correlation length $(q \ll \xi^{-1})$ reveals rigid `conventional plasmon' behaviour at long wavelengths, where the network behaves approximately as a homogeneous elastic medium supporting coherent collective excitations. Larger momenta $ \xi^{-1} \ll q \ll a^{-1}$ produces a rapidly damped response, where $a$ is some microscopic length scale where the phenomenological model breaks down. Larger momenta probes shorter wavelengths, where the anomalous mechanical dynamics associated with vanishing rigidity become apparent, leading to strong damping.

Their irreducible polarizability is~\cite{Thornton2023}
\begin{equation}
\Pi_{irr}^R(q,\omega)
    = \frac{n_0^2 q^2}
    {\rho\omega^2-K_L(\omega)q^2}.
\end{equation}
for $n_0, \rho$ constants, $K_L(\omega)$ a function such that $\Pi_{irr}$ is local~\footnote{Although $K_L(\omega)$ encodes the critical dynamics
associated with the rigidity transition, it is smooth in a
frequency neighbourhood of the nonzero plasma frequency
$\omega_p$, provided that $\omega_p$ does not coincide with
a singularity of $K_L(\omega)$. Since
$\Pi_{\rm irr}^R(q,\omega)/q^2$ is a rational function of
$q^2$ whose denominator is nonvanishing at $q=0$ for
$\omega\neq 0$, its momentum expansion holds in $C^2(I)$
on a sufficiently small compact frequency interval $I$
containing $\omega_p$. The locality condition is therefore
satisfied.}. When expanded in small $q$ gives
\begin{equation}
\begin{aligned}
    \Pi_{irr}^R(q,\omega)
    ={}& \frac{n_0^2}{\rho\omega^2}q^2
    + \frac{n_0^2 K_L(\omega)}
    {\rho^2\omega^4}q^4 + O(q^6).
\end{aligned}
\end{equation}
This example shows that even with spatially-extended power-law critical correlations, the irreducible polarizability can nonetheless be local.

(E) \textit{The holographic Gubser-Rocha model}~\cite{PhysRevD.81.046001} is one example of a gauge-gravity duality. The central idea is that a strongly-interacting quantum field theory (in the boundary) becomes more analytically tractable by mapping to a classical general relativity calculation (in the bulk) in one higher dimension. This is achieved through an identification of the partition functions of both theories. Charge density fluctuations
in the quantum many-body system are encoded
in classical field fluctuations in the gravitational
spacetime. 

The Gubser-Rocha model was previously applied to model various `plasmons' in cuprates~\cite{vandenEede2023Plasmons}. At low temperatures, energies and momenta much smaller than
the Fermi energy and Fermi momentum they calculated in an accurate approximation (Eqn (2) of~\cite{vandenEede2023Plasmons})
\begin{equation}
\Pi^R_{G-R}(\omega,q)
=
\frac{
  q^{2}\left(\omega D + i v_{s}^{2} D_{d}\chi q^{2}\right)
}{
  \omega^{3}
  + i\omega^{2}q^{2}\left(2D_{s}+D_{d}\right)
  - \omega q^{2}v_{s}^{2}
  - i v_{s}^{2}D_{d}q^{4}
}
\end{equation}
for some constants $D,D_d,D_s,v_s,\chi $. We expand in small $q$ to find
\begin{equation}
\begin{aligned}
\Pi^R_{G-R}(\omega,q)
={}& \frac{D}{\omega^2}q^2
+ \frac{i v_s^2 D_d \chi}{\omega^3}q^4 \\
&- \frac{D}{\omega^5}
\left[i\omega^2(2D_s+D_d)-\omega v_s^2\right]q^4
+ O(q^6).
\end{aligned}
\end{equation}
Indeed, $\Pi^R_{G-R}$ is local in the $C^2_{\omega}(I)$ norm~\footnote{Since $\Pi_{ irr}^R(\omega,q)$ is a rational function of $q^2$ and $\omega$, whose denominator is nonvanishing at $q=0$ for $\omega\neq 0$, its momentum expansion holds in $C^2(I)$ on any compact frequency interval $I$ excluding zero.}. 

This example indicates that strongly interacting quantum field theories with gravitational duals may benefit from further classification according to the (non)locality of their irreducible polarizabilities of the boundary charge response.

After going through these examples, we observe that within any theoretical framework, the spatial structure of the irreducible polarizability is a property that deserves careful examination.

\paragraph*{Nonlocal example: superdiffusive model}
It was proposed by the present author recently~\cite{sim2026nonlocalityrelatescupratephotoemission} that the dynamical screening of cuprates is characterized by a charged fluid model with superdiffusive hydrodynamics. This model has an irreducible polarizability
\begin{equation}
    \Pi^{R}_{irr}(q,\omega) = \frac{\sigma q^2}{D_\alpha q^\alpha -i\omega}
\end{equation}
for constants $\sigma,\ D_\alpha>0$ and $\ 1 \le \alpha < 2$. For small $q$, we expand in $\frac{D_\alpha q^{\alpha}}{i\omega}$ to get
\begin{equation}
    \Pi^{R}_{irr}(q,\omega) = \frac{i\sigma q^2}{\omega}[1-\frac{iD_\alpha}{\omega} 
    |q|^\alpha + o(|q|^{\alpha})].
\end{equation}
The second term violates our definition of $\Pi^R_{irr}$ \textit{locality}. Indeed, it is explicitly calculated in~\cite{sim2026nonlocalityrelatescupratephotoemission} that the peak dispersion is $\omega_* \sim q^\alpha$.

In this superdiffusive model, screening was modelled by considering a phenomenological repulsion between charge carriers, decaying with distance as $\sim 1/r^\alpha$. This model thus incorporates the long-range interactions into its irreducible polarizability from the beginning. The model predicts a sharp cross-spectroscopic relation between photoemission exponent $\gamma$ and dielectric loss exponent $\alpha$ as $\alpha = 1/(2-\gamma)$, for $1 \le \gamma <1.5$~\cite{sim2026nonlocalityrelatescupratephotoemission}. Using the model, it was deduced from photoemission self-energy data that $\gamma = 1$ occurs at optimal doping. Thus, $\gamma = 1$ fixes $\alpha = 1$ at optimal doping, scaling as the bare Coulomb interaction $\sim 1/r$ (up to a background dielectric constant). 

Below optimal doping, one cannot expect a screened interaction to be longer-ranged than the bare Coulomb interaction. Thus, it was conjectured that dielectric loss exponent $\alpha_{EELS} = 1$ is fixed in the underdoped regime~\cite{sim2026nonlocalityrelatescupratephotoemission}, until the carrier density is too low for the charged fluid model to apply. This theory is consistent with Schuster's claim that $\omega_* \sim q$ at underdoping $p = 0.10$~\cite{Schuster2010}, with $\alpha_{EELS} = 1$. Schuster also observed that heavily underdoped samples $p=0.05$ no longer displayed a discernible $\sim 1eV$ peak. However, given the error bars in Schuster's experiment, we should not hurry to assert that experimentally $\alpha_{EELS} = 1$ exactly. Further experiments would be helpful. 

We separately emphasize that the self-energy in the underdoped regime can be considerably influenced by complex pseudogap effects~\cite{PhysRevLett.86.4362,Chen2019}. This is likely to cause a breakdown of the relation between loss function and photoemission exponent $\alpha = 1/(2-\gamma)$. Thus the model as presented in~\cite{sim2026nonlocalityrelatescupratephotoemission} is unlikely to explain photoemission data in the more underdoped regime, including nodal-antinodal dichotomies~\cite{reber2015powerlawliquid,Chen2019}.

Once $\alpha = 2$, conventional diffusion is restored, locality of the irreducible polarizability is recovered.

\paragraph*{Conclusion}
We have introduced a precise and economical definition of \textit{local} irreducible polarizability through its analytic structure. Using this definition, we proved a theorem to relate a layered material's irreducible polarizability to its experimentally measured loss function peak dispersion $\omega_* \sim q^{\alpha}$: $\alpha < 2$ is \textit{nonlocal}. We find that a rich variety of theories are contained in the class of \textit{local} irreducible polarizabilities.

We thus argue that qualitatively distinct \textit{nonlocal} models of cuprates are needed, as signatures of nonlocality (made precise by Theorem~\ref{thm:locality}) are experimentally found in an underdoped cuprate's loss function~\cite{Schuster2010, SchusterPhysRevB.86.245112}, with notable mutual consistency in optimal to overdoped cuprates~\cite{sim2026nonlocalityrelatescupratephotoemission}. 

There may exist other nonlocal theories beyond~\cite{sim2026nonlocalityrelatescupratephotoemission} relating the dielectric loss function to other spectroscopies, equally worthy of exploration. Theorem~\ref{thm:locality} nonetheless imposes a fundamental constraint on theories of cuprate strange metals that seek to explain the broad $\sim1eV$ peak.

\paragraph*{Acknowledgement}
This is a follow-up of~\cite{sim2026nonlocalityrelatescupratephotoemission}, originally withheld to avoid overspeculation, until I saw Schuster's PhD thesis~\cite{Schuster2010} on the underdoped cuprate. I thank again those acknowledged in~\cite{sim2026nonlocalityrelatescupratephotoemission}, especially Lin Er Chow and Hexiang Chang for helpful comments on the manuscript. ChatGPT-Plus assisted in converting a hand-drawn image to Fig~\ref{fig:localexamples}, checking that local examples (A) to (E) satisfy Definition~\ref{defn:locality} rigorously in the $C^2_{\omega}(I)$ norm, and formulated the technical proof of simple zeroes case (2) of Theorem~\ref{thm:locality}, I take responsibility for their correctness. I am supported by the CQT Young Researcher Career Development Grant and National Quantum Scholarships Scheme at CQT in Singapore.

\bibliographystyle{apsrev4-2}
\bibliography{references}

\section{Appendix}
\paragraph*{No-go theorem proof}
We write the series for $\coth(x) = \frac{1}{x} + \frac{x}{3}+o(x)$, in turn giving 
\begin{equation}
    V_F(q) = \frac{v^{(-2)}}{q^2} + v^{(0)} + o(1)
\end{equation}
for some coefficients $v^{(n)}$. Therefore 
\begin{equation}
\begin{aligned}
\epsilon(q,\omega)
={}& 1 + \left[\frac{v^{(-2)}}{q^2} + v^{(0)} + o(1)\right] \\
&\quad \times \left[q^2\Pi^{(2)}(0,\omega)
+q^4 \Pi^{(4)}(0,\omega) + o(q^4)\right] \\
={}& \epsilon(0,\omega)
+ \epsilon^{(2)}(0,\omega)q^2
+ o(q^2).
\end{aligned}
\end{equation}
We have two cases (1) $\epsilon(0,\omega) \ne 0$ and (2) $\epsilon(0,\omega) = 0$. 

(1): $\epsilon(0,\omega) = 1+v^{(-2)} \Pi^{(2)}(0,\omega) \ne 0$, then 
\begin{equation}
    L(q,\omega) = -Im[\frac{1}{\epsilon(0,\omega)} - \frac{\epsilon^{(2)}(0,\omega)}{[\epsilon(0,\omega)]^2}q^2 + o(q^2)]
\end{equation}

We apply the Intermediate Value Theorem (along with the maximum assumption) to guarantee the existence of a unique $\omega_*(q)$~\footnote{A maximum is defined by $\partial_{\omega} L(0,\omega_0) = 0, \ \partial^2_\omega L(0,\omega_0) < 0$. By continuity of $\partial^2_\omega L(0,\omega) $ in $\omega$, there exist $\delta, c >0$ s.t. $\forall |\omega-\omega_0|\le \delta,\ \partial^2_\omega L(0,\omega) \le -c$. Locality of $\Pi_{irr}$ in the $C^2_\omega(I)$ norm ensures $\partial_\omega^2L(q,\omega) = \partial_\omega^2L(0,\omega) + O(q^2)$, so that for sufficiently small $q$, $\partial^2_\omega L(q,\omega) \le -c/2 <0$, so $\partial_\omega L(q,\omega)$ is strictly decreasing (later on ensuring uniqueness). Furthermore, for sufficiently small $q$ (depending on $\delta)$, $\partial_\omega L(q, \omega_0 - \delta) > 0, \ \partial_\omega L(q,\omega_0 + \delta) < 0$ so the intermediate value theorem ensures there exists a unique $\omega_*(q) \in [\omega_0 -\delta, \omega_0 + \delta]$ for which $\partial_\omega L(q, \omega_*(q)) = 0$. Furthermore, taking $\delta$ arbitrarily small takes $q \rightarrow 0$ such that $\lim_{q \rightarrow 0}\omega_*(q) = \omega_0$}. We now write the loss function derivative at the maximum as
\begin{equation}
\begin{aligned}
0={}&
\left.\partial_\omega L(q,\omega)
\right|_{\omega=\omega_*(q)}\\
={}&\partial_\omega L^{(0)}(0,\omega_*(q))+q^2\partial_\omega L^{(2)}(0,\omega_*(q))
+o(q^2).
\end{aligned}
\end{equation}
which we use Taylor's Theorem to expand the first term in small $[\omega_*(q)- \omega_0]$ about $\omega_0$, such that 
\begin{equation}
\begin{aligned}
\partial_\omega L^{(0)}(0,\omega_*(q))
={}& \partial_\omega L^{(0)}(0,\omega_0)\\
&+ \partial_\omega^2 L^{(0)}(0,\omega_0)
[\omega_*(q)-\omega_0]\\
&+ o(|\omega_*(q)-\omega_0|).
\end{aligned}
\end{equation}
Here, $\partial_\omega L^{(0)}(0,\omega_0) = \partial_\omega L(0,\omega_0) = 0$ by definition of loss maximum at $q=0$. 

We now use the continuity of $\partial_\omega L^{(2)}(0,\omega_*(q)) = \partial_\omega L^{(2)}(0,\omega_0) + o(1) $ in the above peak condition equation to get
\begin{equation}
\begin{aligned}
0={}&
\left[\partial_\omega^2 L^{(0)}(0,\omega_0)
+o(1)\right]
[\omega_*(q)-\omega_0]\\
&+q^2\left[\partial_\omega L^{(2)}(0,\omega_0)
+o(1)\right].
\end{aligned}
\end{equation}
Making $\omega_*(q)$ the subject of the equation, for small $q$, gives the desired quadratic dispersion
\begin{equation}
    \omega_*(q) = \omega_0 - \frac{\partial_\omega L^{(2)}(0,\omega_0)}{\partial_\omega^2L^{(0)}(0,\omega_0)} q^2 + o(q^2).
\end{equation}

(2): Simple-zero case $\partial_\omega\epsilon(0,\omega_0)\neq 0$

For an idealized undamped plasmon at $q=0$, the loss function
has a delta-function peak at $\omega_0$. However, the
plasmon may acquire damping at nonzero momentum.
The idea of the following proof is to show that the
loss peak follows the zero of the real part of the
dielectric function to quadratic order in momentum,
even when such damping develops.

We first recall a fact from equilibrium linear response,
which simply captures the physical requirement that
the loss function is nonnegative. From the Lehmann
representation of the density response and its relation
to the dielectric function (see Eqs.~(3.51) and (5.14)
of Ref.~\cite{Giuliani2005}), one has
$\operatorname{Im}\epsilon(q,\omega)\geq 0$
for $\omega>0$ in thermal equilibrium.

We decompose the dielectric function as
\begin{equation}
    \epsilon(q,\omega)=a(q,\omega)+ib(q,\omega),
\end{equation}
where $a,b$ are real-valued functions. Since
$b(0,\omega)\geq 0$ and $b(0,\omega_0)=0$,
we have $\partial_\omega b(0,\omega_0)=0$.
The simple-zero condition therefore implies
$\partial_\omega a(0,\omega_0)\neq 0$.

Let $\bar{\omega}(q)$ denote the zero of
$a(q,\omega)$ in a neighbourhood of $\omega_0$.
Applying the same Taylor expansion argument as
in the preceding proof to
$a(q,\bar{\omega}(q))=0$ gives
\begin{equation}
\begin{aligned}
    \bar{\omega}(q)
    ={}& \omega_0
    -\frac{\operatorname{Re}\epsilon^{(2)}(0,\omega_0)}
    {\partial_\omega\operatorname{Re}\epsilon(0,\omega_0)}
    q^2\\
    &+o(q^2).
\end{aligned}
\end{equation}

We now establish the relation between
$\bar{\omega}(q)$ and the actual loss peak
position $\omega_*(q)$. Defining
\begin{equation}
    h(q)=b(q,\bar{\omega}(q)),
\end{equation}
locality in the $C^2_\omega(I)$ norm ensures that
$h(q)=O(q^2)$ and
$\partial_\omega b(q,\bar{\omega}(q))=O(q^2)$.

If $h(q)=0$, the plasmon remains undamped and its
peak position is simply
$\omega_*(q)=\bar{\omega}(q)$.

Otherwise, for $h(q)>0$, the loss function is
\begin{equation}
    L(q,\omega)
    =\frac{b(q,\omega)}
    {a(q,\omega)^2+b(q,\omega)^2}.
\end{equation}
Since $L(q,\bar{\omega}(q))=1/h(q)$ and
$L(q,\omega)\leq 1/(2|a(q,\omega)|)$ wherever
$a(q,\omega)\neq 0$, the simple-zero condition
confines the dominant loss maximum to
$|\omega_*(q)-\bar{\omega}(q)|=O(h(q))$.

We thus introduce the rescaled frequency
$x=[\omega-\bar{\omega}(q)]/h(q)$. Writing
$s=\partial_\omega a(0,\omega_0)\neq 0$,
frequency regularity in the $C^2_{\omega}(I)$ norm ensures that
\begin{equation}
\begin{aligned}
    \frac{a(q,\bar{\omega}(q)+h(q)x)}{h(q)}
    &=sx+o(1),\\
    \frac{b(q,\bar{\omega}(q)+h(q)x)}{h(q)}
    &=1+o(1),
\end{aligned}
\end{equation}
where the remainders vanish in the $C^2$ norm
on bounded intervals of $x$. Consequently,
\begin{equation}
    h(q)L(q,\bar{\omega}(q)+h(q)x)
    \longrightarrow \frac{1}{1+s^2x^2}
\end{equation}
in the same norm.

The limiting Lorentzian has a unique nondegenerate
maximum at $x=0$. By the confinement of the maximum
and the $C^2$ convergence, the dominant loss peak
is unique for sufficiently small $q$ and satisfies
\begin{equation}
    \omega_*(q)-\bar{\omega}(q)
    =o(h(q))=o(q^2).
\end{equation}

Combining the above results, we obtain
\begin{equation}
\begin{aligned}
    \omega_*(q)
    ={}& \omega_0
    -\frac{\operatorname{Re}\epsilon^{(2)}(0,\omega_0)}
    {\partial_\omega\operatorname{Re}\epsilon(0,\omega_0)}
    q^2\\
    &+o(q^2),
\end{aligned}
\end{equation}
regardless of whether the plasmon remains undamped
or acquires damping at nonzero momentum.
This completes the proof of the simple-zero case,
which applies to the idealized $q = 0 $ limits of theoretical models
(A), (B), (D) and (E).
\end{document}